\documentclass[sigconf,nonacm]{acmart}
\usepackage{xspace}
\usepackage{flafter}
\makeatletter
\AtBeginEnvironment{thebibliography}{%
  \if@firstcolumn\balance\else\AddToHookNext{shipout/after}{\balance}\fi}
\makeatother
\AtBeginEnvironment{thebibliography}{\interlinepenalty=10000}
\newcommand{\hitk}{Hit@10\xspace}
\newcommand{\ndcgk}{NDCG@10\xspace}
\newcommand{\hm}{H\&M\xspace}
\newcommand{\tablebodyfont}{\small}

\title[Old Histories, New Catalogs]{Old Histories, New Catalogs: Diagnosing Target Reachability in Dormant Recommendation}

\author{Jiandong Ding}
\orcid{0000-0001-8123-9889}
\affiliation{%
  \institution{Fudan University}
  \city{Shanghai}
  \country{China}}
\email{jdding@fudan.edu.cn}

\begin{document}
\raggedbottom

\begin{abstract}
Can reweighting similarity and popularity recover missed purchases after a long absence? We compare each purchased item with the full catalog on centroid similarity, density similarity, and popularity. If ten items dominate it, no strictly increasing fusion of these signals can rank it in the top ten. We call such targets \emph{blocked} and the rest \emph{reachable}. For shoppers returning after at least a year, 91.91--93.80\% of targets are blocked across three \hm windows with fixed catalogs and pre-return popularity counts. We then study 19,444 held-out September shoppers using completed-window statistics. Of 1,040 reachable targets missed with equal weights on all three signals, 203 enter the top ten under at least one of four alternatives. A single setting chosen on earlier windows yields fewer hits than equal fusion. Updating item representations raises \hitk by 0.737 percentage points for kNN--popularity and 0.209 for equal fusion. With pre-return counts, the 95\% interval for the equal-fusion gain includes zero. Targets that stay reachable contribute most to the kNN gain, while newly reachable targets contribute most to the equal-fusion gain. Our test identifies misses that require more than a change of weights.
\end{abstract}



\maketitle

\section{Introduction}

Suppose a shopper returns after a year away and buys a jacket that the recommender ranked eleventh. \hitk records a miss. Could a different balance between similarity and popularity have brought the jacket into the top ten?

\begin{figure*}[!t]
\centering
\includegraphics[width=.86\textwidth,trim=0 75bp 0 0,clip]{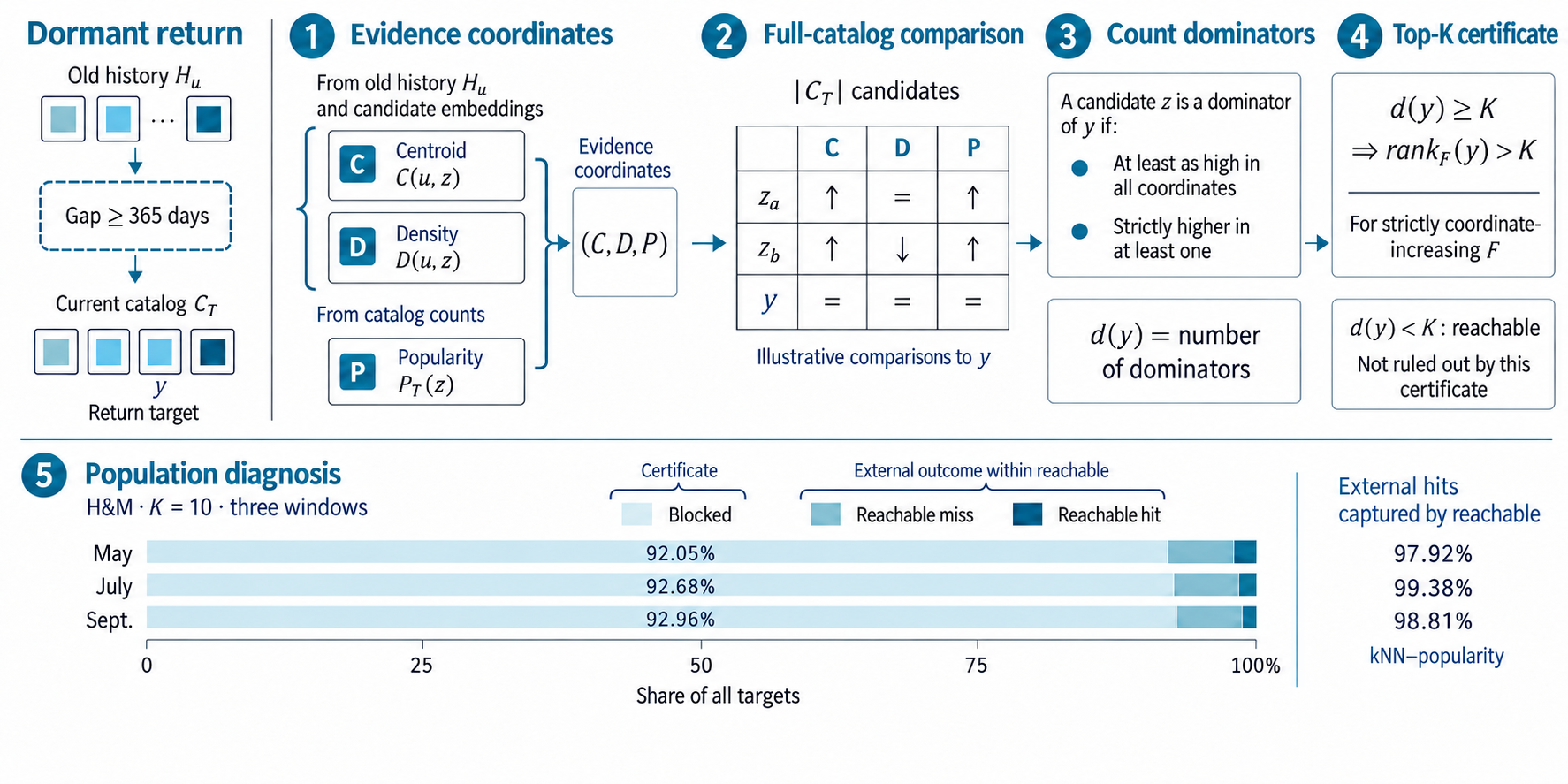}
\Description{For a returning shopper, compare every candidate with the target on centroid similarity, density similarity and popularity. In the example, candidate $z_a$ dominates the target and $z_b$ loses on density. At least K dominators exclude the target from the top K. Fewer do not guarantee retrieval. Stacked bars show blocked targets, reachable misses and reachable hits. Blocked shares are 92.05, 92.68 and 92.96 percent. Reachable targets account for 97.92, 99.38 and 98.81 percent of kNN--popularity hits in May, July and September, respectively.}
\caption{Steps 1--4 test whether the target is blocked. Step 5 partitions each cohort by certificate status and, for reachable targets, by kNN--popularity outcome. Bars use frozen vectors, completed-window counts and catalogs, and $K=10$.}
\label{fig:reachability}
\end{figure*}

The jacket may resemble the average of the shopper's past purchases ($C$), lie near a cluster of them ($D$), or be popular in the new catalog ($P$). If ten items each score at least as high as the jacket on all three signals and higher on at least one, all ten outrank it for any positive weights. The jacket is then \emph{blocked} (Figure~\ref{fig:reachability}). Otherwise it is \emph{reachable}, though a hit is not guaranteed.

We study \hm shoppers returning after at least 365 days. We start with equal fusion ($C+D+P$) and vary the weight on $P$. kNN--popularity uses similarity to the closest past purchase in place of $C$ and $D$, so it can retrieve a blocked item. We track each purchase across a representation update to trace both scorers' gains.

\noindent\textbf{Code.} \url{https://github.com/jdding/old-histories-new-catalogs}

\section{Related Work}

A long absence leaves little recent evidence about a shopper's preferences. Temporal models track preference changes~\cite{koren2009temporal,neupane2022dynamic}, while SASRec~\cite{kang2018sasrec} and HPGR~\cite{chen2026hpgr} use attention to select relevant past actions. For returning users, gap-driven gating adapts pre-gap representations~\cite{ding2026zeroobservation} and RoleGen infers functional roles from browsing histories~\cite{luo2026rolegen}.

The catalog also changes. Invariant learning seeks stable preferences under distribution shifts~\cite{liao2025invariance}. Item descriptions can link old purchases to new candidates. UniSRec learns transferable embeddings from text~\cite{hou2022unisrec} and RecFormer models sequences of item descriptions~\cite{li2023recformer}. We ask which purchases become reachable when item representations change.

Popularity affects measured accuracy~\cite{steck2011popularity} and motivates debiasing methods such as Mult-BiW~\cite{zhu2026multbiw}. Offline comparisons also depend on implementation~\cite{dacrema2019progress}, temporal leakage~\cite{ji2023critical} and candidate sampling~\cite{krichene2020sampled}. Parajuli et al.~\cite{parajuli2026validity} vary candidate sets to assess how closely model rankings agree across sparse and dense feedback. We vary the timing of popularity counts separately from catalog membership.

\section{Protocol and Reachability Certificate}
\label{sec:protocol}

\paragraph{Data and return protocol.}
The \href{https://www.kaggle.com/competitions/h-and-m-personalized-fashion-recommendations}{H\&M Personalized Fashion Recommendations} data cover 31.8M transactions by 1.36M users and 105,542 articles from September 2018 to September 2020. To fix the item vocabulary, we iteratively remove users and articles with fewer than five remaining purchase events from the full log. We map the 91,511 surviving articles and use the original log for cohorts and counts. The 2020 catalog windows [February 1, May 1), [April 1, July 1), and [June 3, September 1) contain 39,260, 37,834, and 40,860 distinct mapped articles purchased in each interval. We name windows by their end dates (Figure~\ref{fig:reachability}).

For each user $u$, we identify the longest purchase gap, from the last purchase date $g_u$ to the next purchase date $r_u$. We require $r_u-g_u\geq365$ days, a mapped purchase on $g_u$, and $r_u\in[\mathrm{start},\mathrm{end}]$. Thus the end date admits returns but adds no catalog purchases. The first transaction in source order on $r_u$ defines target $y_u$, which must belong to the window catalog $\mathcal{C}_T$. Source order does not imply within-day chronology. History $\mathcal{H}^{+}_u$ includes all mapped purchases through $g_u$ in event order, including repeats.
Table~\ref{tab:reachability} compares three retrospective protocols. Completed-window catalogs and counts can include purchases after return. Pre-return counts use only the window prefix $t<r_u$, excluding the entire return day. The event-seen protocol also restricts candidates to items observed in that prefix as a proxy for availability. Absent targets count as misses in the full cohort. We compare certificates only on the common available targets. Both checks retain the full-log vocabulary and cohorts.

\begin{table}[!t]
\centering
\caption{Protocols and blocked shares ($K=10$). For completed-window kNN--popularity, hit capture is the fraction of hits on reachable targets. Reach. miss is the miss rate among reachable targets.}
\label{tab:reachability}
\tablebodyfont
\setlength{\tabcolsep}{2.4pt}
\renewcommand{\arraystretch}{1.08}
\begin{tabular*}{\columnwidth}{@{\extracolsep{\fill}}lll@{}}
\toprule
Protocol & Counts & Candidate items \\
\midrule
Completed window & Whole window & Whole window \\
Pre-return counts & Before return & Whole window \\
Event-seen catalog & Before return & Before return \\
\bottomrule
\end{tabular*}
\par\vspace{3pt}
\begin{tabular*}{\columnwidth}{@{\extracolsep{\fill}}lrrrrr@{}}
\toprule
& & \multicolumn{2}{c}{Blocked share} & \multicolumn{2}{c}{kNN--popularity} \\
\cmidrule(lr){3-4}\cmidrule(l){5-6}
Window & Users & Completed & Pre-return & Hit capture & Reach. miss \\
\midrule
May & 18,437 & 92.05\% & 91.91\% & 97.92\% & 74.33\% \\
July & 27,774 & 92.68\% & 92.71\% & 99.38\% & 76.53\% \\
Sept. & 19,444 & 92.96\% & 93.80\% & 98.81\% & 81.80\% \\
\bottomrule
\end{tabular*}
\end{table}

\paragraph{Evidence coordinates.}
We use centroid similarity $C$, density similarity $D$, and popularity $P$, with larger values preferred. We encode up to 13 nonempty, deduplicated product fields with the Sentence-BERT framework~\cite{reimers2019sbert} and the \href{https://huggingface.co/sentence-transformers/all-MiniLM-L6-v2}{\texttt{all-MiniLM-L6-v2}} checkpoint, normalizing each 384-dimensional output. Both similarity coordinates use the most recent $n_u\leq50$ history embeddings. Centroid similarity compares the candidate with their average: $C(u,y)=\cos(n_u^{-1}\sum_i x_i,e_y)$. Density similarity averages Gaussian-kernel responses from the same past items and maps the result back to a cosine-similarity scale:
\begin{equation}
D(u,y)=1-\sigma\sqrt{-2\log\!\left(\frac{1}{n_u}\sum_i
e^{-(1-\cos(x_i,e_y))^2/(2\sigma^2)}\right)}.
\label{eq:density}
\end{equation}
At $\sigma=0.25$, a candidate's close past-item matches contribute more than distant ones. For popularity, let $c_T(y)$ be the item's purchase count in the catalog window. The certificate uses $P_T(y)=\log(1+c_T(y))/\log(1+\max_z c_T(z))$; the external scorer below uses $p_T(y)=c_T(y)/\max_{z\in\mathcal{C}_T}c_T(z)$. Both scores preserve purchase-count order and default to zero for empty pre-return prefixes. For the certificate and its fusion guarantee, $C,D,P$ denote values rounded to $10^{-6}$. Rankings use the full $\mathcal{C}_T$ and are evaluated with \hitk and \ndcgk~\cite{jarvelin2002ndcg}.

\paragraph{A target-level certificate.}
A catalog item $z$ dominates target $y$ if it is no worse on each of $C,D,P$ and strictly better on at least one. Let $d(y)$ count these items and $\mathcal{J}=\{C,D,P\}$. For positive weights and strictly increasing $\phi_j$, define the score of any candidate $z$ as $F(u,z)=\sum_{j\in\mathcal{J}}w_j\phi_j(j(u,z))$. Then
\begin{equation}
d(y)\geq K\quad\Longrightarrow\quad \operatorname{rank}_{F}(y)>K.
\label{eq:certificate}
\end{equation}
Every dominator outranks $y$ under any fusion strictly increasing in each coordinate. By skyline/skyband dominance~\cite{borzsonyi2001skyline,papadias2005progressive}, $d(y)\geq K$ rules out $y$ (\emph{blocked}). If $d(y)<K$, \emph{reachable} means only that dominance has not ruled out $y$. Whether any linear weighting places it in the top $K$ is a separate question~\cite{mouratidis2018uncertain,chen2023whynot}. Merely nondecreasing rules such as min or max can tie dominators with $y$, making ranks depend on tie-breaking.

\paragraph{Scoring and evaluation.}
Let $M(u,y)=\max_i\cos(x_i,e_y)$ over the same history. kNN--popularity ranks by $(M+p_T)/2$, rounding the final score to $10^{-6}$ and breaking ties by ascending article ID. Its use of a single best match places it outside the $C,D,P$ family. Equal fusion sums the rounded $C,D,P$ coordinates. $K=10$ aligns with \hitk and \ndcgk; Section~\ref{sec:diagnosis} checks $K\in\{1,5,20\}$. For user-disjoint evaluation of representations learned from May/July histories (Section~\ref{sec:gains}), we exclude all May/July users from the September window, leaving 19,444. Nominal, marginal 95\% intervals use 2,000 paired-user bootstrap resamples, with 1,000 for the three-window comparison of frozen and learned vectors in Section~\ref{sec:gains}. Learned comparisons resample per-user means over three fixed checkpoints, conditional on those checkpoints.

\section{Evidence Barriers and Reachable Misses}
\label{sec:diagnosis}

\paragraph{Most targets are blocked.}
With fixed catalogs and pre-return counts, over 91\% of targets are blocked in each window. Reachable targets capture 97.76--99.10\% of kNN hits, versus 97.92--99.38\% with completed-window counts (Table~\ref{tab:reachability}). In September, pre-return counts raise blockage by 0.833 points (95\% CI $[0.638,1.034]$) and lower \hitk by 0.149 points ($[-0.262,-0.041]$). Restricting the catalog as well retains over 98\% of targets, of which 91.8--93.8\% are blocked. With frozen MiniLM and completed-window counts, blockage spans 88.34--98.40\% for $K\in\{1,5,20\}$.

\paragraph{Does reweighting help?}
Using frozen vectors and completed-window counts, we hold $w_C=w_D$ and vary $w_P/w_C$ over $1/4$, $1/2$, $1$, $2$ and $4$. Equal fusion hits 328 of 1,368 reachable September targets. Of the 1,040 misses, 203 (19.52\%) appear in the top ten under at least one alternative. Choosing per purchase in hindsight thus covers 531 targets (38.82\%). Maximizing May/July \hitk with equal weight per distinct user selects $(w_C,w_D,w_P)=(1,1,2)$. This shared setting gains 73 hits and loses 82 relative to equal fusion, leaving 319 hits.

\begin{table}[!t]
\centering
\caption{Two exclusion tests on first items in the September window. B and R denote blocked and reachable. The last two columns count top-ten hits with frozen vectors and completed-window counts.}
\label{tab:cross}
\tablebodyfont
\begin{tabular*}{\columnwidth}{@{\extracolsep{\fill}}ccrrr@{}}
\toprule
$C,D,P$ & $M,p$ & Targets & kNN--popularity & Equal $C{+}D{+}P$ \\
\midrule
B & B & 17,744 & 0 & 0 \\
B & R & 332 & 3 & 0 \\
R & B & 278 & 0 & 10 \\
R & R & 1,090 & 249 & 318 \\
\midrule
\multicolumn{2}{l}{Total} & 19,444 & 252 & 328 \\
\bottomrule
\end{tabular*}
\end{table}

\paragraph{Which targets change when the evidence changes?}
In September, $M,p$ rounded to $10^{-6}$ block 92.69\% of targets, close to 92.96\% for $C,D,P$. Yet 610 labels differ (Table~\ref{tab:cross}). The three $C,D,P$-blocked kNN hits rank 6th, 8th and 10th. Their 13, 18 and 12 dominators all have lower maximum similarity. Each target has zero $M,p$ dominators. Conversely, equal fusion hits 10 targets blocked on $M,p$. A dominator can tie its target after rounding $(M+p_T)/2$. Requiring a strictly higher score preserves all first-item $M,p$ labels. In September, $C,D,P$ admit 102 more targets than $(C,P)$ and 71 more than $(D,P)$. Neither kNN nor any of the five fusions hits these additional targets.

\paragraph{Does the first purchase represent the basket?}
Gusak et al.~\cite{gusak2025split} contrast the first held-out item with all held-out items. We compare the first item with all distinct articles bought on the return day. Of 65,007 user--article pairs, 34 are outside the catalog and count as misses without a certificate. Averaging each user's $C,D,P$ blocked share over in-catalog purchases gives 92.95\%, a change of $-0.015$ percentage points from the first item (95\% CI $[-0.259,0.211]$). Yet 1,974 of the 18,076 users with a blocked first item (10.92\%) buy a reachable item that day. All in-catalog purchases are blocked for 82.81\% of users. kNN--popularity and equal fusion hit at least one item for 4.56\% and 4.42\% of users, respectively. Averaging hits divided by full basket size gives Recall@10 of 1.47\% and 1.74\%, respectively.

\paragraph{Long-gap returns are more often blocked.}
We match returns after at least 365 days to returns after 1--30 days on window, history length $n_u$, target purchase count and return week. These controls use completed-window counts and catalogs. Pairs cover 19.47--25.83\% of dormant users. Within pairs, the blocked share is 10.20--14.80 percentage points higher for long gaps (paired 95\% intervals exclude zero in each window). Product mix and seasonal turnover may still differ.

\paragraph{Does reachability distinguish hits at equal demand?}
Frozen kNN--popularity \hitk is 4.39--7.23 points higher for reachable targets within the same article and 3.67--5.92 points higher within the same purchase count. Strata containing both groups cover 19.8--24.0\% and 37.4--43.8\% of users, respectively. We weight differences by $n_Rn_B/(n_R+n_B)$ for group sizes $n_R,n_B$. Within purchase counts, 9,999 fixed-margin permutations give two-sided $p<0.001$ in each window.

\paragraph{What does popularity alone capture?}
To match the size of the reachable set in September, we take the smallest popularity cutoff covering at least 1,368 targets. The top 85 articles cover 1,372. This retrospective screen and the reachable set each contain 249 of 252 kNN hits, with 247 in common. Coverage depends on the scorer, however. The same cutoff misses 176 of 328 equal-fusion hits.

\paragraph{When does similarity distinguish hits?}
For kNN hits versus misses, unrounded $C$ and $D$ have AUC 0.649--0.687 overall but 0.315--0.361 among reachable targets. In this subset, popularity has AUC 0.939--0.944 and correlates negatively with both similarities (Spearman $\rho$ from $-0.68$ to $-0.65$). Pairing reachable hits and misses with equal purchase counts in the same window gives similarity AUC 0.766--0.879 (ties count half). In 5,473 of 5,483 pairs, different shoppers bought the same article. This comparison largely measures how well one article matches different histories.

\begin{table}[!t]
\centering
\caption{Completed-window blockage and kNN--popularity \hitk. Only September excludes all training and validation users. Learned rows average three seeds. Bold changes have 95\% intervals excluding zero.}
\label{tab:intervention}
\tablebodyfont
\setlength{\tabcolsep}{1.0pt}
\renewcommand{\arraystretch}{1.03}
\begin{tabular*}{\columnwidth}{@{\extracolsep{\fill}}llrrrr@{}}
\toprule
Window & Vectors & $C,D,P$ blocked & Hit@10 & $\Delta$ (pp) & 95\% CI (pp) \\
\midrule
May & Frozen & 92.05\% & 2.08\% & -- & -- \\
        & Learned & 89.77\% & 2.17\% & $+0.087$ & $[-0.103,0.257]$ \\
July & Frozen & 92.68\% & 1.73\% & -- & -- \\
        & Learned & 90.01\% & 1.99\% & $\boldsymbol{+0.260}$ & $[0.096,0.406]$ \\
Sept. & Frozen & 92.96\% & 1.30\% & -- & -- \\
        & Learned & 90.29\% & 2.03\% & $\boldsymbol{+0.737}$ & $[0.581,0.885]$ \\
\bottomrule
\end{tabular*}
\end{table}

\section{Where Model Gains Come From}
\label{sec:gains}

\paragraph{Updating item representations.}
In September, swapping the frozen MiniLM encoder for \href{https://huggingface.co/BAAI/bge-small-en-v1.5}{\texttt{bge-small-en-v1.5}} changes 735 labels and leaves 93.33\% blocked. For the learned update, we start from MiniLM and adapt GRU4Rec~\cite{hidasi2016gru4rec} to text embeddings. We fix histories, catalogs and scoring rules and evaluate training, dimension reduction and normalization jointly.

GRU4Rec-SBERT shares a 384-to-128 linear projection, LayerNorm and $\ell_2$ normalization across history and candidate items. For next-item training, projected histories pass through dropout and a GRU. Its normalized final state scores projected items by temperature-scaled dot product. Histories retain repeats through $g_u$. In-batch cross-entropy uses the first example per distinct target in each batch.

We split eligible May/July users 90/10, yielding 86,117 training examples from 28,518 users and 9,704 validation examples from 3,195 users. For seeds 42--44 we select checkpoints by pre-gap validation NDCG@10 against 1,000 uniform negatives per target, breaking ties by higher Hit@10 then lower mean rank. We exclude both sets of users from September.

\paragraph{Direct sequence scoring.}
For 19,444 held-out September users, we rank all 40,860 projected items by dot product with the normalized GRU state, without explicit popularity or tuning for returns. Mean \hitk is 0.574\% (112, 106 and 117 hits for seeds 42--44). Both scorers below keep the projected vectors and discard the GRU state.

\begin{figure}[!t]
\centering
\includegraphics[width=\columnwidth]{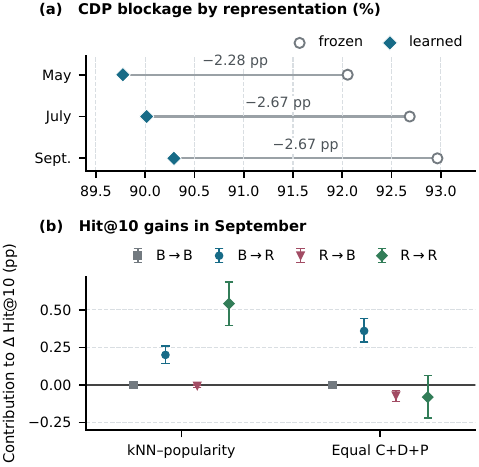}
\Description{Panel a shows lower blockage with learned item representations in three completed-window cohorts. Panel b compares all four CDP transitions in the September window under kNN-popularity and equal C+D+P fusion using the same learned representations. Persistently reachable targets provide the largest kNN gain contribution, while newly reachable targets provide the largest positive equal-fusion contribution. Points are full-cohort net Hit@10 percentage-point contributions averaged over three fixed checkpoints; bars are nominal paired-user 95 percent intervals from 2000 resamples.}
\caption{(a) Blockage before and after the update. (b) September window gains by $C,D,P$ transition for both scorers (B blocked, R reachable). Points show three-seed mean contributions with 95\% paired-user intervals.}
\label{fig:response}
\end{figure}

\paragraph{Blockage after the update.}
The blocked share falls by 2.28--2.67 percentage points under completed-window statistics (Figure~\ref{fig:response}a). With kNN--popularity, \hitk rises in the July and September windows (Table~\ref{tab:intervention}) and NDCG@10 rises in all three. Paired intervals exclude zero for each of these changes. NDCG@10 rises most in the September window, from $0.0066$ to $0.0107$ (95\% CI for the change $[0.0034,0.0048]$). About four in five reachable targets still miss on average across seeds.

\paragraph{Where do the gains come from?}
Figure~\ref{fig:response}(b) groups purchases by $C,D,P$ status before and after the update. For each scorer, a group's contribution is its net change in hits divided by 19,444. The four contributions, averaged over seeds, sum to the change in \hitk.

In the September window, targets that stay reachable contribute $+0.542$ points to kNN versus $+0.201$ for newly reachable targets. This order holds in every seed. The $R\to B$ group costs 0.005 points, and $B\to B$ contributes zero (values rounded). The three blocked kNN hits in Table~\ref{tab:cross} become reachable and remain hits in every seed. Equal fusion rises from 1.687\% to 1.896\% ($+0.209$ points, 95\% CI $[0.048,0.381]$). Newly reachable targets contribute $+0.360$ points ($[0.286,0.441]$), partly offset by losses elsewhere.

\paragraph{What survives the time cutoff?}
With pre-return counts and the full September catalog, kNN gains $+0.773$ points ($[0.609,0.950]$) and equal fusion $+0.147$ ($[-0.021,0.326]$). The largest contributions still come from $R\to R$ and $B\to R$, respectively. Restricting the catalog to items seen before return excludes 118 targets. Counting them as misses among all 19,444 users gives $+0.780$ points for kNN ($[0.609,0.936]$) and $+0.147$ for equal fusion ($[-0.024,0.317]$). Both pre-return intervals for equal fusion include zero.

\section{Discussion and Conclusion}

In September, four alternative weightings together recover one in five reachable purchases missed by equal fusion. A single setting chosen on earlier windows gains 73 hits but loses 82. Other weights may recover more.

The representation update reduces blockage. Even so, purchases that stay reachable account for most of the kNN gain.

The certificate applies to individual purchases. Average blockage barely changes when we consider the full return-day basket, yet 10.92\% of shoppers with a blocked first item buy a reachable item that day. We study one fashion dataset, where compatible garments can be dissimilar~\cite{vasileva2018fashion}. A complementary purchase need not signal a change in taste.

If ten other items dominate the jacket ranked eleventh, tuning these three weights cannot bring it into the top ten. The evidence, the candidate set or the scoring family must change.

\section*{Ethical Considerations}
This study uses public, deidentified interaction data solely for aggregate offline analysis. Purchase-derived candidate sets approximate item availability. Popularity can concentrate exposure in deployment. We use it only for offline scoring and diagnosis.

\bibliographystyle{ACM-Reference-Format}
\bibliography{references}

\end{document}